\documentclass[sigconf, nonacm]{acmart}

\usepackage{pvldb}%

\makeatletter
\renewcommand{\@ACM@checkaffil}{%
  \if@ACM@instpresent\else
    \ClassWarningNoLine{\@classname}{No institution present for an affiliation}%
  \fi
}
\makeatother

\makeatletter
\let\pvldb@topmatter\vldbtopmatter
\renewcommand\vldbtopmatter{%
  \let\paper@vspace@acm\@vspace \let\paper@vspacer@acm\@vspacer
  \let\@vspace\@vspace@orig \let\@vspacer\@vspacer@orig
  \pvldb@topmatter
  \let\@vspace\paper@vspace@acm \let\@vspacer\paper@vspacer@acm}
\AddToHook{begindocument/before}{\let\paper@check@eq\@check@eq
  \let\@check@eq\@gobbletwo}
\AddToHook{begindocument/end}{\let\@check@eq\paper@check@eq}
\makeatother

\makeatletter
\newcommand{\authorrowbreak}{%
  \if@ACM@anonymous\else
    \g@addto@macro\addresses{%
      \gdef\and{\@typeset@author@bx\par\noindent\hspace*{-1em}}}%
  \fi}
\makeatother

\usepackage{graphicx}
\usepackage{subcaption}
\usepackage{xcolor}
\usepackage{enumitem}
\usepackage{tabularx}
\usepackage[most]{tcolorbox}
\newif\ifarxiv
\arxivtrue

\renewcommand\vldbdoi{XX.XX/XXX.XX}
\renewcommand\vldbpages{XXX-XXX}
\renewcommand\vldbavailabilityurl{https://github.com/harvardMadsys/hf-hub-characterization}

\definecolor{dkgreen}{rgb}{0,0.6,0}
\definecolor{gray}{rgb}{0.5,0.5,0.5}
\definecolor{mauve}{rgb}{0.58,0,0.82}
\definecolor{codegreen}{rgb}{0,0.6,0}
\definecolor{codegray}{rgb}{0.5,0.5,0.5}
\definecolor{codepurple}{rgb}{0.58,0,0.82}
\definecolor{backcolour}{rgb}{0.95,0.95,0.92}
\definecolor{light-gray}{gray}{0.95}
\definecolor{americanrose}{rgb}{1.0, 0.01, 0.24}
\definecolor{darkGreen}{RGB}{34, 139, 34}

\newtcolorbox{ImplBox}{
    breakable,
    width=\columnwidth,
    title={Implication},
    boxrule=.3mm,
    colback=white,
    coltitle=white,
    left=.5mm,
    right=.5mm,
    top=.5mm,
    bottom=.5mm,
    fontupper=\itshape
}

\begin{document}

\title{Characterizing a Petabyte-Scale ML Artifact Hub: Storage, Access, and Lineage on Hugging Face\ifarxiv\else. [Experiment, Analysis \& Benchmark]\fi}
\author{Haoran Ni}
\affiliation{%
  \institution{Harvard University}}

\author{Yunjia Zheng}
\affiliation{%
  \institution{Harvard University}}

\author{Tingfeng Lan}
\affiliation{%
  \institution{University of Virginia}}
\authorrowbreak

\author{Zirui Wang}
\affiliation{%
  \institution{University of Virginia}}

\author{Zhaoyuan Su}
\affiliation{%
  \institution{Snowflake AI Research}}

\author{Yue Cheng}
\affiliation{%
  \institution{University of Virginia}}

\author{Juncheng Yang}
\affiliation{%
  \institution{Harvard University}}

\begin{abstract}
Machine learning (ML) artifact hubs have become essential infrastructure for sharing models and datasets, but their rapid growth presents significant challenges for efficient storage, access, and processing. We conduct a longitudinal characterization of over 4 million model and dataset repositories on Hugging Face spanning four years.

Our analysis reveals several surprising findings: (1) ML artifact creation continues to accelerate; (2) datasets are growing faster than models; and (3) storage consumption and download demand diverge sharply. Specifically, model downloads concentrate heavily on a few popular models, whereas dataset storage is dominated by a few massive collections.
Further analysis reveals substantial lineage relationships among models and datasets, suggesting opportunities for storage deduplication and compression. We also find that emerging dataset formats offer limited benefits over existing formats.
Together, these findings highlight the need for ML artifact management systems that account for 
lineage-aware storage, popularity-based caching, 
and application-specific access patterns. 
Our dataset and dashboard are available at \url{https://huggingface.co/spaces/harvardMadsys/hf-hub-dashboard}.
\end{abstract}

\maketitle

\ifarxiv
\pagestyle{plain}
\else
\vldbtopmatter
\fi

\section{Introduction}
\label{sec:introduction}

Machine learning (ML) development increasingly depends on artifact hubs such as Hugging Face to share models and datasets. These hubs resemble source-code repositories, but their contents are dominated by large binary artifacts: model weights, training checkpoints, and collections of text, images, video, and sensor data. As the ecosystem grows, organizing, preserving, and delivering these artifacts has become a data management problem at petabyte scale.

\begin{figure}[!tbp]
    \centering
    \begin{subfigure}[t]{0.48\columnwidth}
      \centering
      \includegraphics[width=\linewidth]{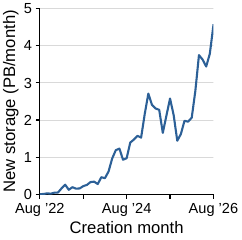}
      \caption{Storage added.}
      \label{fig:hub-growth-a}
    \end{subfigure}\hfill
    \begin{subfigure}[t]{0.48\columnwidth}
      \centering
      \includegraphics[width=\linewidth]{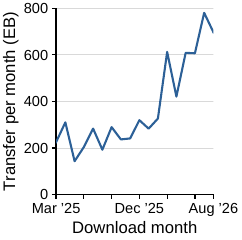}
      \caption{Estimated transfer volume.}
      \label{fig:hub-growth-b}
    \end{subfigure}
    \vspace{-0.8em}
    \caption{Storage of new repositories by creation month and estimated monthly transfer volume.\vspace{-0.8em}}
    \Description{Storage of new repositories by creation month and estimated monthly transfer volume.}
    \label{fig:hub-growth}
  \end{figure}

The scale of this workload is growing rapidly (Figure~\ref{fig:hub-growth}).
Repositories created each month over March--August 2026 hold an average of
3.7\,PB of latest storage, up 64\% from those created in the same months of 2025.
Estimated monthly transfer volume increased by 2.7$\times$ over the same
period.\footnote{We estimate transfer volume as downloads multiplied by the
repository's latest size. This is an upper estimate, because it assumes that
every download fetches the whole repository.}

Yet we still have a limited understanding of this workload. Prior studies of ML hubs have examined model reuse, documentation, licensing, and ecosystem lineage~\cite{jiang2023ptm,castano2024evolution,longpre2024provenance,horwitz2025atlas}.
They largely treat each repository as one abstract object and rely on declared metadata. This leaves open several questions about the data within repositories: what content occupies the most space, how often it is accessed, how it derives from other artifacts, and how its organization affects retrieval and loading.

These questions matter because ML artifacts are not independent.
A model may retain thousands of training checkpoints or be published in many quantized representations. A dataset may be copied, filtered, merged, or re-encoded from another dataset. These relationships affect which artifacts can share storage and which can be reconstructed from their parents. Access patterns determine what needs to be readily available, while file formats and loading paths affect how efficiently applications consume it. Understanding this ML artifact workload therefore requires examining content, access, history, and lineage together.

In this work, we bridge this gap with a large-scale analysis of the Hugging
Face model and dataset hub. As of August~31, 2026, our collected data cover
3.03\,M model repositories and 1.03\,M dataset repositories. They hold
66.6\,PB of versioned model storage (39.9\,PB latest) and 30.9\,PB of versioned
dataset storage (27.1\,PB latest). We organize the
data into three tables. The model table records creation times,
latest and versioned storage, parameter counts, weight formats,
checkpoint histories, and inferred lineage. The dataset table records creation
times, latest and versioned storage, file formats, modalities, provenance, and lineage
(Table~\ref{tab:release-data}). The download table records 175 million daily model and dataset download
counts since February~28, 2025.

We combine daily Hub snapshots with measurements from repository files,
weight headers, and commit histories. Because important attributes are often
missing from Hub metadata, we use tool-using agents to infer model and dataset
lineage, dataset modality, and dataset provenance from repository contents.
This lets us relate what is stored to how it is produced and accessed.
We also compare dataset formats and loading paths to examine how data
organization affects application performance.

Our main findings are:
\begin{enumerate}[leftmargin=*,itemsep=2pt,topsep=3pt]
  \item \textbf{Quantized variants dominate model storage.}
  Among models with known lineage, quantized variants hold 61.0\% of latest
  storage. Most use GGUF (GGML Universal File), a single-file format for
  quantized inference~\cite{gguf}. The median GGUF repository stores 11
  quantization types at different precisions.

  \item \textbf{Fine-tunes cluster around popular parents.}
  Among fine-tunes with resolved parents, the 100 most reused parents account
  for nearly half of both repositories and stored bytes.

  \item \textbf{Checkpoint repositories are large but rarely downloaded.}
  Verified checkpoint repositories constitute only 0.54\% of model
  repositories but hold 27.9\% of versioned model storage and receive
  just 0.31\% of 30-day downloads.

  \item \textbf{Dataset storage is growing faster than model storage.}
  Over the year ending August 2026, dataset storage grew by an average
  21.7\% per quarter, compared with 16.8\% for models. Newer dataset cohorts
  also devote more storage to media, sensor recordings, and simulation outputs.

  \item \textbf{Models concentrate downloads, while datasets concentrate storage.}
  The top 0.1\% of repositories receive 92.0\% of model downloads but
  55.7\% of dataset downloads. The largest 1\% hold 84\% of dataset
  bytes but 49\% of model bytes.

  \item \textbf{Established formats remain competitive for dataset loading.}
  We find no consistent winner among Parquet, tar, Lance, and Vortex.
  Their relative performance depends on data modality and the loading path.
\end{enumerate}

These findings point to different management needs for hot and cold artifacts,
related model states, and expanding datasets. They show why ML hubs need to
manage artifacts according to their relationships, demand, and use in
applications. This means deciding what to keep readily available, what to
share or reconstruct, and how to organize data for efficient loading.
Our code is available at \url{https://github.com/harvardMadsys/hf-hub-characterization}.

\section{Background}
\label{sec:background}

This section introduces how the Hugging Face Hub organizes models and datasets into file repositories, manages versions and derived artifacts, and supports artifact retrieval and loading. These mechanisms provide the context for our analysis of storage, access, and lineage.

\subsection{Repository Organization}
\label{sec:background:organization}

\noindent\textbf{Model repositories.}
\label{sec:background:models}
A model repository typically contains weight files, configuration and tokenizer files, and a model card~\cite{mitchell2019modelcards}. Weights are stored in formats such as safetensors~\cite{safetensors}, PyTorch checkpoints, and GGUF~\cite{gguf}, which packs metadata and quantized tensors into one file. A repository may hold checkpoints from different training steps or weights at several precisions (called \emph{quantization types} in GGUF). Each set of weights resides in a single file or across multiple \emph{shards}.

\label{sec:background:datasets}
\noindent\textbf{Dataset repositories.}
A dataset repository usually contains data files and a dataset card. The data may be organized into subsets or train/test splits, and distributed across multiple shard files. Common formats include
Parquet~\cite{parquet}, CSV, and JSON/JSONL for records; tar and ZIP
for archives; and NumPy and HDF5 for numerical arrays. Media may be
stored as individual files with accompanying metadata or embedded
within records or archives. These formats organize data differently:
Parquet groups values by column, while WebDataset tar shards group
the files belonging to each sample~\cite{aizman2019webdataset}.

\subsection{Versioning and Artifact Lineage}
\label{sec:background:management}
\noindent\textbf{Revision history.}
Model and dataset repositories use Git version control~\cite{hfdocs2026repos}. Authors publish changes through commits, and users can select revisions by branch, tag, or commit. Replacing or deleting a file in the latest revision does not remove earlier versions retained in repository history~\cite{hfdocs2026storagelimits}. A training checkpoint can therefore remain accessible through revision history even after it is removed from the latest file tree.

\noindent\textbf{Relationships across repositories.}
Artifact lineage describes how models and datasets are derived from
existing artifacts. A model may be derived from a parent model through
fine-tuning or quantization. A dataset may be constructed by filtering, merging, or transforming existing datasets. Model cards can declare parent models through \texttt{base\_model}~\cite{hfdocs2026modelcards}, while dataset cards can describe data sources and processing steps~\cite{hfdocs2026datasetcardtemplate}. These declarations are optional, so repository metadata may provide only a partial view of artifact lineage.

\noindent\textbf{Storage reuse.}
Large files are stored remotely, with Git tracking pointers to their contents~\cite{hfdocs2026xet}. The Hub previously used Git Large File Storage (Git LFS)~\cite{gitlfs}, which reuses identical files. Its successor,
Xet, supports finer-grained reuse by dividing files into content-defined chunks and sharing identical chunks across files and revisions~\cite{low2023gitfordata,hf2024xetchunks}. In both systems, reuse depends on exact byte matches. Thus, numerically similar model weights or differently encoded versions of the same dataset may not benefit from deduplication.

\subsection{Artifact Access and Use}
\label{sec:background:access}
\noindent\textbf{Artifact retrieval.}
Hub APIs allow users to download individual files or repository snapshots at a specified revision~\cite{hfdocs2026downloads}. Snapshot downloads can be filtered by filename, allowing users to retrieve selected model representations, checkpoints, or dataset shards without downloading the entire repository. Users select files through these APIs; Xet manages the underlying storage chunks internally.

\noindent\textbf{Dataset loading.}
Hugging Face's \texttt{datasets} library~\cite{lhoest2021datasets} supports downloading data for local use or streaming examples on demand~\cite{hfdocs2026streaming}. For map-style loading, the library prepares an Arrow representation for indexed access, while streaming reads examples progressively from source files~\cite{hfdocs2026datasettypes}. Applications can also read source files directly using each format's native reader. Training pipelines then preprocess the data, for example by tokenizing text or decoding media, and assemble examples into batches. Loading performance therefore depends on the source format, the local data representation, and the processing steps applied to the data.

\noindent\textbf{Download statistics.}
The Hub's public download counters measure requests rather than completed transfers.
For models, downloads are counted through requests to designated files, such as
\texttt{config.json}, with counting rules that vary by library and
format~\cite{hfdocs2026modeldownloads}. For datasets, requests to the same repository from the same IP address within a five-minute window count as a single download~\cite{hfdocs2026datasetdownloads}. These statistics indicate access demand,
but they do not report transferred bytes or distinguish full downloads from selective retrieval and streaming.

\section{Dataset and Methodology}
\label{sec:methodology}

We characterize publicly listed model and dataset repositories on the Hugging Face Hub, examining their storage, downloads, contents, and relationships. We combine daily Hub snapshots with file-level measurements and inferred labels, then validate the labels against reference annotations.

\subsection{Dataset Construction}
\label{sec:method:data}

We construct a longitudinal dataset by integrating daily Hub snapshots~\cite{fahlgren2024hubstats}, spanning July~2024 through September~2026, with direct repository measurements and agent-based annotations. At our measurement cutoff of August~31, 2026, our dataset covers 3.03\,M model repositories and 1.03\,M dataset repositories. Unless otherwise stated, all measurements use this cutoff. 

\begin{table}[t]
  \centering
  \newlength{\releasegroupw}\settowidth{\releasegroupw}{Checkpoints}
  \newlength{\releasesourcew}\settowidth{\releasesourcew}{commit history}
  \caption{Information collected for 3.03\,M model repositories and 1.03\,M dataset repositories as of August~31, 2026.}
  \label{tab:release-data}
  \begin{tabularx}{\columnwidth}{@{}p{\releasegroupw} >{\raggedright\arraybackslash}X p{\releasesourcew}@{}}
    \toprule
    Group & Fields & Source \\
    \midrule
    \multicolumn{3}{@{}l}{\textbf{Model repositories}} \\
    \midrule
    Repository   & repository ID, creation time     & snapshot \\
    Downloads    & 30-day and daily downloads       & snapshot \\
    Storage      & latest and versioned storage     & Hub API \\
    Size         & parameter count                  & weight headers \\
    Format       & weight file format               & weight headers \\
    Checkpoints  & version count, upload intervals  & commit history \\
    Lineage      & relation and parent              & agent \\
    \midrule
    \multicolumn{3}{@{}l}{\textbf{Dataset repositories}} \\
    \midrule
    Repository   & repository ID, creation time     & snapshot \\
    Downloads    & 30-day and daily downloads       & snapshot \\
    Storage      & latest and versioned storage     & snapshot, API \\
    Format       & bytes per file format            & file tree \\
    Labels       & modality, provenance             & agent \\
    Lineage      & relation and parents             & agent \\
    \bottomrule
  \end{tabularx}
\end{table}

We link snapshots using immutable repository IDs to track repositories across renames and deletions. We distinguish a repository's \emph{latest storage}, the sum of file sizes at the tip of \texttt{main}, from its \emph{versioned storage}, which counts bytes retained across all revisions, branches, and tags; unless stated otherwise, storage refers to latest storage. The snapshots provide repository metadata, cumulative download counts, and dataset latest storage. Daily differences in download counts yield a 175-million-row download history beginning February~28, 2025.

We supplement these records with model latest and versioned storage, parameter counts, weight formats, and checkpoint histories from Hub APIs, weight headers, and commit histories. For datasets, we also collect versioned storage, file trees, formats, schemas, and documentation. Table~\ref{tab:release-data} summarizes the collected data. We release these data as three Parquet tables at \url{https://huggingface.co/datasets/harvardMadsys/hf-hub-characterization}, with a script that recomputes this paper's hub-wide numbers.

\subsection{Agent-Based Labeling}
\label{sec:method:labeling}

Hub metadata does not consistently capture the properties needed for our analysis. Model repositories often omit parent relationships, dataset modality tags can be inaccurate, and dataset provenance lacks a dedicated metadata field. Repository files provide additional evidence, but their heterogeneous structures make fixed inspection rules insufficient. We therefore combine rule-based extraction from metadata with a large language model (LLM) agent that selectively inspects repository contents to infer four properties:

\begin{itemize}[leftmargin=*]
  \item \emph{Dataset modality}: The modalities present, including text, images, audio, and tabular data. A repository may contain multiple modalities.
  \item \emph{Dataset provenance}: How the content came into existence: collected from existing sources, human-created, model-generated, sensor-captured, or simulated.
  \item \emph{Dataset lineage}: Whether content is original, copied, selected, transformed, extended, or generated from parent datasets, identifying parents where possible.
  \item \emph{Model lineage}: The parent model and derivation relationship, including fine-tuning, adaptation, quantization, merging, or copying.
\end{itemize}

\noindent\textbf{Dataset labeling.}
Labeling all 1.03 million dataset repositories would be costly. Since dataset storage is highly concentrated, we focus on the 73\,K repositories of at least 10\,GB, which collectively account for 98.5\% of dataset storage. We use an LLM agent to infer dataset modality, provenance, and lineage for these repositories by examining their contents. The agent inspects the files of ungated repositories, while gated repositories and cases that cannot be resolved through file inspection fall back to available README information and schemas.

\noindent\textbf{Model labeling.}
Unlike datasets, model storage is less concentrated, so we attempt lineage classification for all 3.03 million model repositories. To reduce labeling costs, we first identify straightforward cases using rule-based extraction, including \texttt{base\_model} declarations, adapter and GGUF metadata, configuration files, and naming patterns. We also use an LLM to classify additional repositories from README text. For the remaining 567\,K repositories, we invoke an agent to gather further evidence through file inspection.

\noindent\textbf{Agent workflow.} 
We use DeepSeek-V4-Flash~\cite{dsv4} as the underlying agent model, with task-specific instructions for dataset and model labeling. Each agent begins with the repository's file tree, file sizes, available schemas, configuration files, and README. Based on this initial evidence, the agent either produces a classification or selects a tool to gather additional information. For example, the agent may inspect file headers and sample records to identify dataset modality and provenance, examine candidate parent datasets to infer dataset lineage, or inspect weight metadata and configuration files to determine model lineage. After each step, the agent reassesses the accumulated evidence. It then either invokes another tool or returns a structured classification with a confidence level and supporting justification. Throughout, file contents take precedence over repository names, tags, and descriptions. Inferred parent relationships also require supporting file or configuration evidence. Sample downloads are capped at 512\,MB per repository.

\subsection{Label Validation and Cost}
\label{sec:method:validation}
\label{sec:method:cost}

\begin{table}[t]
  \centering
  \caption{Labeling cost and validation scores.\vspace{-0.8em}}
  \label{tab:agent-tasks}
  \label{tab:labeling-cost}
  \label{tab:validation}
  \label{tab:labeling-validation}
  \label{tab:cross-model}
  \setlength{\tabcolsep}{4pt}
  \begin{tabular}{@{}lrrc@{}}
    \toprule
    Task & Repos & Cost & Accuracy \\
    \midrule
    Dataset modality   &  55.4\,K &  \$41 & 99.7\% \\
    Dataset provenance &  70.5\,K &  \$73 & 99.2\% \\
    Dataset lineage    &  67.9\,K &  \$61 & 93.9\% \\
    Model lineage      & 567.5\,K & \$346 & 89.5\% \\
    \bottomrule
  \end{tabular}
  \vspace{-0.8em}
\end{table}

We evaluate the inferred labels against independently obtained reference annotations (Table~\ref{tab:validation}).

\noindent\textbf{Reference-label validation.}
For \textit{model lineage}, we use author-declared parents as reference labels. We sample 500 repositories with declared parents in proportion to repository size, hide their declarations and README files, and evaluate whether the agent can recover the parent model and derivation relationship from repository files alone (\emph{hidden-declaration test}).
Dataset repositories lack an equivalent standardized parent declaration. For each \textit{dataset labeling} task, we therefore construct an \emph{LLM-adjudicated development set} of 100 repositories annotated by Claude (Opus or Fable) using the same class definitions. We manually inspect uncertain cases, such as those requiring file comparisons with suspected parents. Each reference set covers all classes and known difficult cases, along with repositories sampled in proportion to size. Table~\ref{tab:validation} reports byte-weighted accuracy against these reference annotations, defined as the storage share of reference repositories whose predicted labels match. Unlike the model-lineage reference labels, the dataset annotations are primarily generated by another language model and should not be interpreted as fully human-verified ground truth. %

\noindent\textbf{Labeling cost.}
The full labeling run uses two H200 GPUs for 144 GPU-hours, with an equivalent estimated API cost of \$521 (Table~\ref{tab:labeling-cost}).

\noindent\textbf{Limitations.}
Our study covers only publicly listed repositories, including gated ones but excluding private repositories, which account for approximately half of the artifacts hosted on Hugging Face~\cite{boudier2025shadow}. In addition, Hugging Face reports download counts at the repository level, without indicating whether individual files or entire repositories were downloaded. Estimates of transfer volume are therefore approximate.
\section{Models}
\label{sec:model}
\label{sec:model-findings}

A model on the Hub may have several related artifacts. The same weights
may be published at several precisions, adapted through fine-tuning, or saved
at successive stages of training. These relationships create opportunities to
share storage, while download demand determines what needs to be readily
available. We first examine which models occupy storage and attract downloads,
then look at quantized variants, fine-tunes, and checkpoint histories to
understand where related weights can be stored more efficiently.

\subsection{Small Models Drive Downloads; Large Models Fill Storage}
\label{sec:model:overview}
\label{sec:model-overview}

  \begin{figure}[!tbp]
    \centering
    \begin{subfigure}[t]{0.48\columnwidth}
      \centering
      \includegraphics[width=\linewidth]{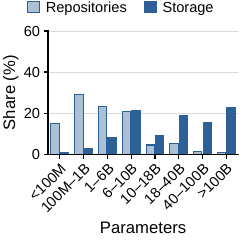}
      \caption{Repositories and storage.}
      \label{fig:model-scale-storage-downloads-a}
    \end{subfigure}\hfill
    \begin{subfigure}[t]{0.48\columnwidth}
      \centering
      \includegraphics[width=\linewidth]{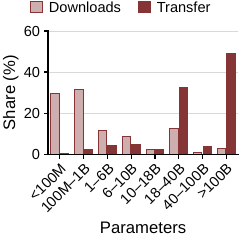}
      \caption{Downloads and bytes.}
      \label{fig:model-scale-storage-downloads-b}
    \end{subfigure}
    \vspace{-0.8em}
    \caption{Small models dominate downloads; large models dominate storage and estimated transfer volume.\vspace{-0.8em}}
    \Description{Small models dominate downloads; large models dominate storage and estimated transfer volume.}
    \label{fig:model-scale-storage-downloads}
  \end{figure}

\noindent\textbf{Small models account for most repositories and downloads, while large models hold most bytes stored and transferred.}
Among models with known parameter counts, those below 1\,B parameters receive
60.9\% of downloads but occupy only 4.1\% of storage. Conversely, models
with at least 6\,B parameters hold
87.6\% of storage and account for 92.6\% of estimated transferred bytes
(Figure~\ref{fig:model-scale-storage-downloads}).
Compact encoders illustrate this small-model demand. The 23\,M-parameter
\texttt{all-MiniLM-L6-v2} alone receives 10.4\% of downloads in this
population, while Llama and Qwen dominate large-model storage. Serving the
most downloads therefore calls for different priorities from reducing stored bytes.

  \begin{figure}[!tbp]
    \centering
    \begin{subfigure}[t]{0.48\columnwidth}
      \centering
      \includegraphics[width=\linewidth]{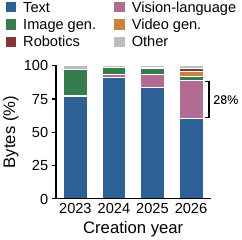}
      \caption{New model storage by task.}
      \label{fig:model-shift-a}
    \end{subfigure}\hfill
    \begin{subfigure}[t]{0.48\columnwidth}
      \centering
      \includegraphics[width=\linewidth]{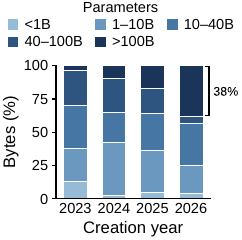}
      \caption{New storage by param count.}
      \label{fig:model-shift-b}
    \end{subfigure}
    \vspace{-0.8em}
    \caption{Vision-language and very large models account for a growing share of new model storage.\vspace{-0.8em}}
    \Description{Vision-language and very large models account for a growing share of new model storage.}
    \label{fig:model-shift}
  \end{figure}

\noindent\textbf{New uploads are shifting toward multimodal and very large models.}
The models adding to this storage footprint are also changing.
Vision-language models grew from 2.2\% of new model bytes in 2024 to
28.4\% in 2026, while text-only models' share declined
(Figure~\ref{fig:model-shift-a}). Over the same period, models above
100\,B parameters increased from 9.8\% to 38.3\% of new bytes
(Figure~\ref{fig:model-shift-b}), led by large mixture-of-experts releases
and their quantized variants.
Both shifts span thousands of uploader accounts. Very large models and
vision-language models increasingly shape storage growth, while compact
encoders still attract many downloads.

  \begin{figure}[!tbp]
    \centering
    \includegraphics[width=\columnwidth]{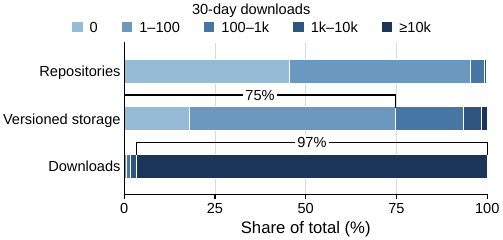}
    \vspace{-1.6em}
    \caption{Unpopular models account for most versioned storage.}
    \Description{Unpopular models account for most versioned storage.}
    \label{fig:model-cold-storage}
  \end{figure}

\noindent\textbf{Most storage belongs to rarely downloaded repositories.}
We next examine how much storage belongs to models with little recent
download activity. Across all 3.03\,M model repositories, those downloaded
fewer than 100 times over August 2--31, 2026 hold 75\% of versioned storage
but receive only 0.5\% of downloads. At the other extreme, 0.3\% of
repositories receive 96.6\% of
downloads while holding just 1.6\% of versioned storage
(Figure~\ref{fig:model-cold-storage}).

\begin{ImplBox}
\noindent\textbf{Cache popular models and tier rarely downloaded models.}
Choose cached models according to both download frequency and size: serving
many requests for small models may save fewer transferred bytes than serving
fewer requests for large ones. Use cheaper storage for rarely downloaded
models when latency permits.
\end{ImplBox}

\subsection{Quantized Variants Dominate Model Storage}
\label{sec:quantized-models}
\label{sec:model:derived}

While download activity informs where models should be stored, relationships among model weights reveal opportunities to reduce storage costs. We examine four types of model derivatives: \emph{quantized models}, which represent weights at lower precision; \emph{fine-tuned models}, whose weights are modified through additional training; \emph{adapters}, which store learned parameters applied to a frozen parent; and \emph{merged models}, which combine weights from multiple models. We call unparented root models from which other repositories derive \emph{base models}, although they may not be trained from scratch.

  \begin{figure}[!tbp]
    \centering
    \begin{subfigure}[t]{0.48\columnwidth}
      \centering
      \includegraphics[width=\linewidth]{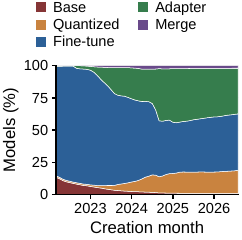}
      \caption{Share of model repositories.}
      \label{fig:quantized-storage-share-a}
    \end{subfigure}\hfill
    \begin{subfigure}[t]{0.48\columnwidth}
      \centering
      \includegraphics[width=\linewidth]{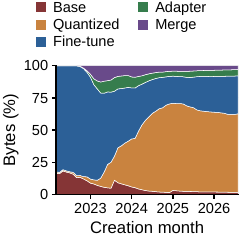}
      \caption{Share of stored bytes.}
      \label{fig:quantized-storage-share-b}
    \end{subfigure}
    \vspace{-0.8em}
    \caption{Fine-tuned models and adapters contribute to model counts, while quantized models dominate storage footprint.\vspace{-0.8em}}
    \Description{Fine-tuned models and adapters contribute to model counts, while quantized models dominate storage footprint.}
    \label{fig:quantized-storage-share}
  \end{figure}

\noindent\textbf{Smaller quantized models collectively consume more storage than their parents.} 
Among models with known lineage, \textit{quantized models account for 17.9\% of repositories but 61.0\% of total latest storage} (Figure~\ref{fig:quantized-storage-share}).
Although quantization reduces the size of individual models, publishers often release multiple quantized variants of the same parent. 
These variants collectively consume 4.7$\times$ as much versioned storage as their parents. 
This suggests that the proliferation of quantized variants can outweigh the storage savings from lower-precision representations for an ML artifact hub. 

  \begin{figure}[!tbp]
    \centering
    \begin{subfigure}[t]{0.48\columnwidth}
      \centering
      \includegraphics[width=\linewidth]{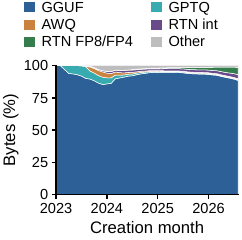}
      \caption{Share of cumulative bytes.}
      \label{fig:quant-trends-a}
    \end{subfigure}\hfill
    \begin{subfigure}[t]{0.48\columnwidth}
      \centering
      \includegraphics[width=\linewidth]{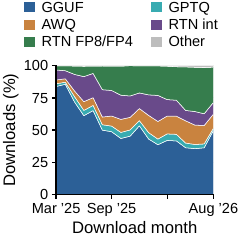}
      \caption{Share of monthly downloads.}
      \label{fig:quant-trends-b}
    \end{subfigure}
    \vspace{-0.8em}
    \caption{GGUF dominates storage among quantized models while demand shifts toward low-precision floating-point representations.\vspace{-0.8em}}
    \Description{GGUF dominates storage among quantized models while demand shifts toward low-precision floating-point representations.}
    \label{fig:quant-trends}
  \end{figure}

\noindent\textbf{GGUF dominates quantized model storage.}
We examine the distribution of quantization methods, including GGUF block
quantization~\cite{gguf}, calibration-based GPTQ~\cite{frantar2022gptq}
and AWQ~\cite{lin2024awq}, and round-to-nearest (RTN) integer and FP8/FP4 quantization.
We identify the quantization method for 83\% of repositories, accounting for 96\% of quantized model storage.
GGUF has consistently dominated storage, accounting for 88.5\% of quantized model bytes as of August 2026 (Figure~\ref{fig:quant-trends-a}).

\noindent\textbf{Download demand is shifting toward low-precision floating-point representations.}
Despite GGUF's dominance in storage, its share of monthly downloads declined from 84\% in March 2025 to 36\% in July 2026. Meanwhile, RTN FP8/FP4 quantization grew from 3.3\% to 36\% of downloads over the same period (Figure~\ref{fig:quant-trends-b}).
This divergence between storage footprint and download demand suggests that storage management should account for changing representation preferences rather than storage volume alone. 

  \begin{figure}[!tbp]
    \centering
    \begin{subfigure}[t]{0.48\columnwidth}
      \centering
      \includegraphics[width=\linewidth]{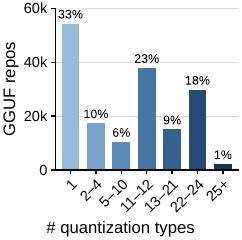}
      \caption{Repository counts.}
      \label{fig:gguf-precision-ladder-a}
    \end{subfigure}\hfill
    \begin{subfigure}[t]{0.48\columnwidth}
      \centering
      \includegraphics[width=\linewidth]{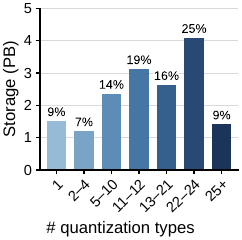}
      \caption{Versioned storage.}
      \label{fig:gguf-precision-ladder-b}
    \end{subfigure}
    \vspace{-0.8em}
    \caption{GGUF storage is dominated by repositories holding many quantization types of the same weights.\vspace{-0.8em}}
    \Description{GGUF storage is dominated by repositories holding many quantization types of the same weights.}
    \label{fig:gguf-precision-ladder}
  \end{figure}

\begin{figure}[!tbp]
    \centering
    \begin{subfigure}[t]{0.48\columnwidth}
      \centering
      \includegraphics[width=\linewidth]{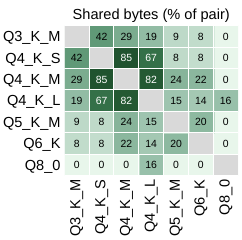}
      \caption{Shared tensors across types in a GGUF release.}
      \label{fig:quant-tensor-dedup-a}
    \end{subfigure}\hfill
    \begin{subfigure}[t]{0.48\columnwidth}
      \centering
      \includegraphics[width=\linewidth]{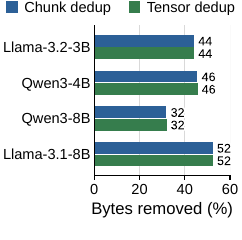}
      \caption{Bytes removed per release.}
      \label{fig:quant-tensor-dedup-b}
    \end{subfigure}
    \vspace{-0.8em}
    \caption{Quantization types in a GGUF release share whole tensors, so content-defined chunking removes no more bytes than storing each tensor once.\vspace{-0.8em}}
    \Description{Quantization types in a GGUF release share whole tensors, so content-defined chunking removes no more bytes than storing each tensor once.}
    \label{fig:quant-tensor-dedup}
  \end{figure}

\noindent\textbf{GGUF releases contain substantial redundancy across quantization types.}
A typical GGUF repository contains 11 quantization types, and repositories with more types account for most versioned storage (Figure~\ref{fig:gguf-precision-ladder}). 
Different quantization types, such as \texttt{Q4\_K\_S} and \texttt{Q4\_K\_M}, each encode a complete model but use different precisions for selected tensors.
Since quantization operates at the tensor level, \textit{many tensors remain identical across types, creating opportunities for deduplication}. 
For example, in one Llama-3.1-8B-Instruct release, identical tensors account for 85\% of the combined bytes of \texttt{Q4\_K\_S} and \texttt{Q4\_K\_M} (Figure~\ref{fig:quant-tensor-dedup-a}).

\noindent\textbf{Tensor deduplication matches content-defined chunking with orders of magnitude fewer index entries.}
GGUF metadata allows us to identify and hash individual tensors without decoding their weights. We compare tensor deduplication, which stores each unique tensor once, against content-defined chunking (CDC)~\cite{muthitacharoen2001lbfs,xia2016fastcdc}, which deduplicates variable-sized chunks. 
Across randomly sampled GGUF repositories, tensor deduplication reduces storage by 32--52\% per repository (44\% overall), closely matching CDC with an average chunk size of 64\,KiB (Figure~\ref{fig:quant-tensor-dedup-b}). 
This suggests that most redundancy occurs at the tensor level, with finer-grained chunking providing little additional benefit. However, CDC requires 165--388$\times$ as many index entries because it tracks individual chunks rather than entire tensors.

\begin{ImplBox}
\noindent\textbf{Share identical tensors across quantized variants.}
GGUF variants of the same model often repeat entire tensors. Tensor deduplication achieves the same effect as CDC while significantly reducing metadata size.
\end{ImplBox}

\subsection{Fine-Tunes Cluster Around Popular Parents}
\label{sec:finetuned-models}
\label{sec:model:derived:classes}

Fine-tuning creates another type of model lineage: weights are updated by additional training. We observe that \textit{fine-tuned models account for 43.7\% of repositories and 29.4\% of storage footprint} (Figure~\ref{fig:quantized-storage-share}). 
In this section, we examine which models are fine-tuned, how fine-tunes cluster around shared parents, and whether their changed weights remain similar enough to reduce storage.

  \begin{figure}[!tbp]
    \centering
    \begin{subfigure}[t]{0.48\columnwidth}
      \centering
      \includegraphics[width=\linewidth]{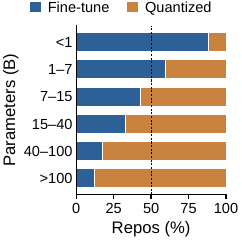}
      \caption{Shares by parameter count.}
      \label{fig:finetune-size-a}
    \end{subfigure}\hfill
    \begin{subfigure}[t]{0.48\columnwidth}
      \centering
      \includegraphics[width=\linewidth]{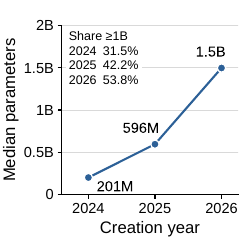}
      \caption{Median size of new fine-tunes.}
      \label{fig:finetune-size-b}
    \end{subfigure}
    \vspace{-0.8em}
    \caption{Fine-tunes are typically smaller than quantized models, but new fine-tunes are growing larger.\vspace{-0.8em}}
    \Description{Fine-tunes are typically smaller than quantized models, but new fine-tunes are growing larger.}
    \label{fig:finetune-size}
  \end{figure}

\noindent\textbf{Fine-tuning is shifting toward larger, general-purpose models.}
Fine-tunes remain smaller than quantized models overall, but the median size
of new fine-tunes increased from 201\,M parameters in 2024 to 1.5\,B in
2026 (Figure~\ref{fig:finetune-size}). The shift comes from changes in which
models are adapted: the median new Llama fine-tune actually became smaller
over this period. As more fine-tunes contain large sets of weights,
publishing and retrieving each one independently becomes more expensive.

  \begin{figure}[!tbp]
    \centering
    \includegraphics[width=\columnwidth]{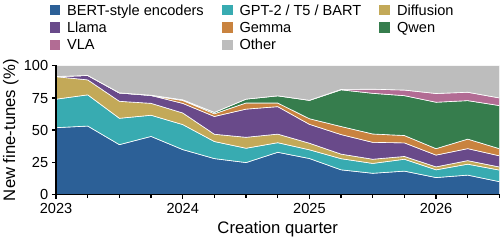}
    \vspace{-1.6em}
    \caption{Fine-tuning has shifted from task-specific models toward general-purpose LLMs.}
    \Description{Fine-tuning has shifted from task-specific models toward general-purpose LLMs.}
    \label{fig:finetune-bases}
  \end{figure}

This change in parent choice is visible in Figure~\ref{fig:finetune-bases},
which traces the shift from BERT-style encoders,
earlier text models, and diffusion models toward Llama and then Qwen. Qwen
became the largest series in mid-2025 and accounts for 32.8\% of new
fine-tunes in 2026. Text generation has displaced some classification
activity, while vision-language and vision-language-action models are emerging.
These trends also hold across distinct uploader accounts, showing that the
shift extends beyond a few prolific publishers.

  \begin{figure}[!tbp]
    \centering
    \includegraphics[width=\columnwidth]{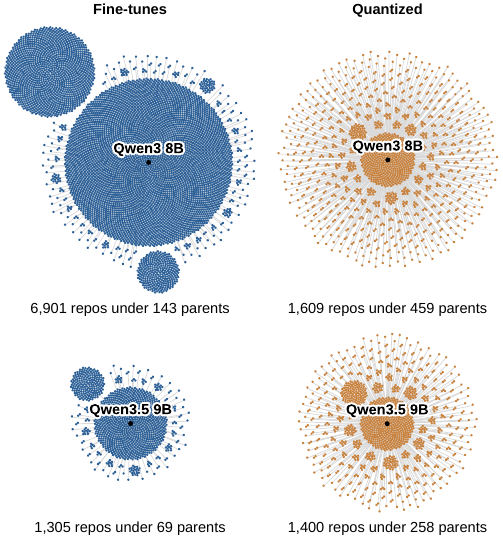}
    \vspace{-1.6em}
    \caption{Fine-tunes cluster around fewer parents than quantized models (Qwen3~8B above; Qwen3.5~9B below).}
    \Description{Fine-tunes cluster around fewer parents than quantized models (Qwen3~8B above; Qwen3.5~9B below).}
    \label{fig:lineage-fanout}
  \end{figure}

\noindent\textbf{Fine-tunes share a small set of parents.}
Within these series, many fine-tunes start from the same parent weights.
Among fine-tunes with resolved parents, the 100 most reused parents account for
48.6\% of repositories and 49.4\% of bytes. Figure~\ref{fig:lineage-fanout}
illustrates this concentration for Qwen3~8B and Qwen3.5~9B: each dot is a
repository, grouped by its direct parent. In both lineage trees, \textit{roughly 70\% of
fine-tunes descend directly from the root, whereas quantized variants are
spread across more parents}. Parent identity therefore provides a practical way to group related fine-tunes and choose candidates for shared storage. 

  \begin{figure}[!tbp]
    \centering
    \begin{subfigure}[t]{0.48\columnwidth}
      \centering
      \includegraphics[width=\linewidth]{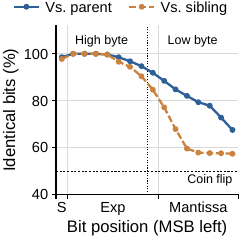}
      \caption{Bit-level identity.}
      \label{fig:finetune-redundancy-a}
    \end{subfigure}\hfill
    \begin{subfigure}[t]{0.48\columnwidth}
      \centering
      \includegraphics[width=\linewidth]{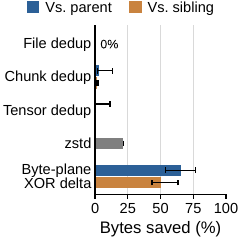}
      \caption{Savings by technique.}
      \label{fig:finetune-redundancy-b}
    \end{subfigure}
    \vspace{-0.8em}
    \caption{Fine-tunes retain compressible similarity to both parents and siblings. Bars show medians and interquartile ranges.\vspace{-0.8em}}
    \Description{Fine-tunes retain compressible similarity to both parents and siblings. Bars show medians and interquartile ranges.}
    \label{fig:finetune-redundancy}
  \end{figure}

\noindent\textbf{Fine-tuned models retain substantial numerical similarity but little byte-level redundancy.}
To measure how much similarity persists after fine-tuning, we randomly sample ten direct fine-tunes of Qwen3~8B that retain the parent's bfloat16 (BF16) tensor layout. We then compare each fine-tune against both the parent and its siblings. We find that the high byte of each weight remains identical to the parent's in a median of 93.6\% of weights, while the low byte changes more frequently (Figure~\ref{fig:finetune-redundancy-a}). Despite this numerical similarity, scattered byte-level changes limit the effectiveness of exact deduplication: file-, chunk-, and tensor deduplication eliminate at most 3.3\% of storage~\cite{su2024compressibility}.

To exploit similarity within individual weights, we evaluate the byte-plane XOR delta, as explored in ZipLLM~\cite{wang2026zipllm}, which groups weight differences by byte position.
Using the parent model as a reference, this approach reduces storage by a median of 65.7\%, compared with 50.7\% using a sibling fine-tune and 21.7\% with Zstandard (zstd) alone (Figure~\ref{fig:finetune-redundancy-b}).
Sibling models provide weaker references than parents, yet they still yield substantial savings. Systems can therefore reduce storage by encoding weights against related models already in storage.

\begin{ImplBox}
\noindent\textbf{Store fine-tunes as deltas from related models.}
Use lineage to find a parent or sibling already in storage, then encode the
fine-tune's weight differences against that reference. This captures numerical
similarity within a lineage tree even when exact deduplication finds little
reuse.
\end{ImplBox}

\subsection{Checkpoint Repositories Are Large but Rarely Downloaded}
\label{sec:checkpoints}
\label{sec:model:checkpoint}
\label{sec:model-opportunities}
\label{sec:checkpoint-repositories}
\label{sec:model:checkpoint:overview}

Related weights also accumulate within a single repository as checkpoints
saved during training. To study these histories, we screen 35,427 repositories
whose versioned storage is at least $100\times$ their latest
storage. We verify 16,529 using commit counters, checkpoint branches, or
framework markers and rewritten weights. This screen targets repositories
with large histories and does not identify every repository that contains
checkpoints.

\begin{table}[t]
  \centering
  \caption{Checkpoint repositories consume disproportionate storage but attract little demand.}
  \label{tab:checkpoint-storage-traffic}
  \setlength{\tabcolsep}{3.5pt}
  \begin{tabular}{@{}lrrr@{}}
    \toprule
    Measure & Checkpoint repos & All models & Share \\
    \midrule
    Repositories              & 16,529   & 3.03\,M  & 0.54\% \\
    Versioned storage         & 18.6\,PB & 66.6\,PB & 27.9\% \\
    Downloads, 30-day         & 9.45\,M  & 3.05\,B  & 0.31\% \\
    Downloads, all-time       & 115\,M   & 72.1\,B  & 0.16\% \\
    \bottomrule
  \end{tabular}
\end{table}

\noindent\textbf{Large checkpoint histories attract little download activity.}
The verified checkpoint repositories make up only 0.54\% of model repositories but hold
18.6\,PB, or 27.9\% of versioned model storage. They receive only
0.31\% of 30-day downloads
(Table~\ref{tab:checkpoint-storage-traffic}). More than one third have no
recorded downloads at all. Repository-level counts do not reveal which
checkpoint was retrieved, but show that these large histories belong to rarely
downloaded repositories.

  \begin{figure}[!tbp]
    \centering
    \begin{subfigure}[t]{0.48\columnwidth}
      \centering
      \includegraphics[width=\linewidth]{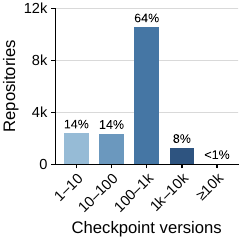}
      \caption{Number of repositories.}
      \label{fig:checkpoint-version-counts-a}
    \end{subfigure}\hfill
    \begin{subfigure}[t]{0.48\columnwidth}
      \centering
      \includegraphics[width=\linewidth]{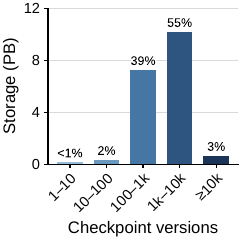}
      \caption{Versioned storage.}
      \label{fig:checkpoint-version-counts-b}
    \end{subfigure}
    \vspace{-0.8em}
    \caption{Deep histories dominate versioned checkpoint storage.\vspace{-0.8em}}
    \Description{Deep histories dominate versioned checkpoint storage.}
    \label{fig:checkpoint-version-counts}
  \end{figure}

  \begin{figure}[!tbp]
    \centering
    \begin{subfigure}[t]{0.48\columnwidth}
      \centering
      \includegraphics[width=\linewidth]{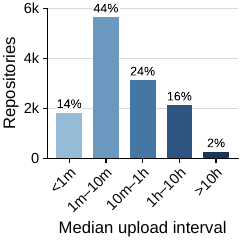}
      \caption{Number of repositories.}
      \label{fig:checkpoint-upload-intervals-a}
    \end{subfigure}\hfill
    \begin{subfigure}[t]{0.48\columnwidth}
      \centering
      \includegraphics[width=\linewidth]{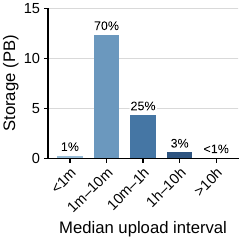}
      \caption{Versioned storage.}
      \label{fig:checkpoint-upload-intervals-b}
    \end{subfigure}
    \vspace{-0.8em}
    \caption{Frequent uploads dominate versioned checkpoint storage.\vspace{-0.8em}}
    \Description{Frequent uploads dominate versioned checkpoint storage.}
    \label{fig:checkpoint-upload-intervals}
  \end{figure}

\noindent\textbf{Checkpoint histories are deep and frequently updated.}
To understand how these histories accumulate so many bytes, we examine how
many versions are retained and how often new ones are uploaded. Repositories
retaining at least 1,000 checkpoint versions account for 58\% of versioned checkpoint storage
(Figure~\ref{fig:checkpoint-version-counts}). Among
repositories with meaningful upload intervals, those with median intervals of
1--10 minutes account for 70\% of bytes
(Figure~\ref{fig:checkpoint-upload-intervals}).
Much of this storage comes from retaining many versions of large model
weights, often uploaded minutes apart, in rarely downloaded repositories.

  \begin{figure}[!tbp]
    \centering
    \begin{subfigure}[t]{0.48\columnwidth}
      \centering
      \includegraphics[width=\linewidth]{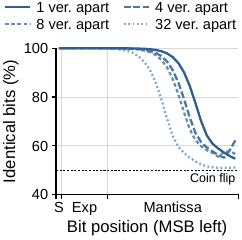}
      \caption{Bit-level identity.}
      \label{fig:checkpoint-redundancy-a}
    \end{subfigure}\hfill
    \begin{subfigure}[t]{0.48\columnwidth}
      \centering
      \includegraphics[width=\linewidth]{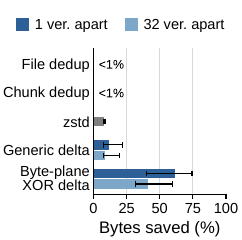}
      \caption{Savings by technique.}
      \label{fig:checkpoint-redundancy-b}
    \end{subfigure}
    \vspace{-0.8em}
    \caption{The byte-plane XOR delta captures redundancy missed by chunk deduplication (medians and interquartile ranges).\vspace{-0.8em}}
    \Description{The byte-plane XOR delta captures redundancy missed by chunk deduplication (medians and interquartile ranges).}
    \label{fig:checkpoint-redundancy}
  \end{figure}

\noindent\textbf{Numerical deltas capture changes that generic deduplication misses.}
Successive checkpoints record the same model at different stages of training,
so their weights may differ only slightly. In the histories we examine,
adjacent versions retain nearly all high-order weight bits, with more
changes toward the low-order bits
(Figure~\ref{fig:checkpoint-redundancy-a}). A median 57\% of bytes match at the same positions, but scattered
changes leave almost no file- or chunk-level duplicates.

To test whether this similarity is compressible, we apply the byte-plane XOR
delta proposed by ZipNN~\cite{hershcovitch2025zipnn}. Corresponding weights
are XORed and the resulting bytes grouped by position within each weight.
Grouping differences this way brings the largely unchanged high-order bytes
together, making them easier to compress. This reduces an adjacent checkpoint
by a median 61\%, compared with essentially no savings
from file or chunk deduplication. Even checkpoints 32 versions apart yield
median savings of 41\% (Figure~\ref{fig:checkpoint-redundancy-b}). This
similarity across versions means checkpoints need not always use their
immediate predecessors as compression references.

\begin{ImplBox}
\noindent\textbf{Use weight-aware delta compression for model versioning.}
Git-based model repositories can preserve version history while storing
checkpoint weights as deltas. Aligning corresponding weights and encoding
differences by byte position captures similarity that content-defined chunking
misses.
\end{ImplBox}

In summary, efficient model storage management requires considering both download demand and relationships among model weights. 
Download patterns inform which models should remain readily accessible, while model lineage and version history reveal opportunities to reduce storage through tensor deduplication and compression of weight differences. 

\section{Datasets}
\label{sec:dataset}
\label{sec:dataset-findings}
Datasets on the Hub span text, media, and numerical data. Managing such heterogeneous datasets requires understanding how they are derived, stored, and used.
We first characterize
dataset growth, content, and demand, then examine lineage to identify
opportunities and limits for reuse. Finally, we study how compression,
file layout, and loading paths affect storage and retrieval performance.

\subsection{Datasets Are Growing Faster and Expanding Beyond Text}
\label{sec:dataset-growth}
\label{sec:dataset-storage-access}
\label{sec:dataset-workload}
\label{sec:dataset-footprint-popularity}
\label{sec:dataset-popularity}
\label{sec:dataset-concentration}
\label{sec:dataset-content}
\label{sec:dataset-modality}
\label{sec:dataset-provenance}

\noindent\textbf{Dataset storage is catching up with model storage.}
From August 2025 to August 2026, cumulative dataset storage grew by an average of 21.7\% per quarter, outpacing the 16.8\% quarterly growth of model storage.
Although models still occupy more storage, the gap is narrowing.

\begin{figure}[!tbp]
    \centering
    \includegraphics[width=\columnwidth]{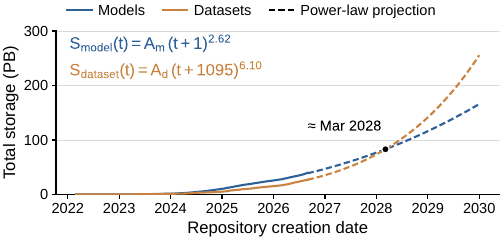}
    \vspace{-1.6em}
    \caption{Dataset storage grows faster than model storage.}
    \Description{Dataset storage grows faster than model storage.}
    \label{fig:dataset-storage-growth}
  \end{figure}

To project storage forward, we fit a curve to each daily cumulative storage
series from March 2022 to August 2026. We use a power law,
$S(t)=A(t+t_0)^b$, where $t$ is days since 1~March~2022. Taking
the logarithm of both sides turns the power law into a straight line,
$\ln S = \ln A + b\ln(t+t_0)$, so we estimate $A$ and $b$ by linear
regression. The regression gives more weight to recent days so that the
projection follows the current trend: a day's weight halves for every
60~days before the end of the data, so a day six months earlier counts
one-eighth as much as the last day. For $t_0$, which shifts the time
origin, we try different values and keep the one with the smallest weighted error.
The fitted trends project that dataset storage will surpass model storage around March 2028 (Figure~\ref{fig:dataset-storage-growth}).
This trend highlights the growing importance of datasets in storage capacity planning.

\begin{figure}[!tbp]
    \centering
    \begin{subfigure}[t]{0.48\columnwidth}
      \centering
      \includegraphics[width=\linewidth]{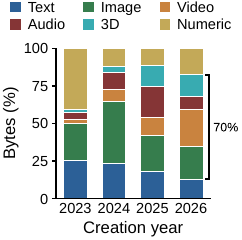}
      \caption{Modality by creation year.}
      \label{fig:dataset-shift-a}
    \end{subfigure}\hfill
    \begin{subfigure}[t]{0.48\columnwidth}
      \centering
      \includegraphics[width=\linewidth]{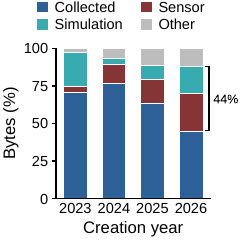}
      \caption{Provenance by creation year.}
      \label{fig:dataset-shift-b}
    \end{subfigure}
    \vspace{-0.8em}
    \caption{Recent dataset cohorts devote larger storage shares to media, sensor recordings, and simulation outputs.\vspace{-0.8em}}
    \Description{Recent dataset cohorts devote larger storage shares to media, sensor recordings, and simulation outputs.}
    \label{fig:dataset-shift}
  \end{figure}

\noindent\textbf{Newer datasets increasingly shift beyond text.}
We examine the changing composition of datasets by grouping repositories by creation year and modality.
The share of storage occupied by text datasets declined from 25.6\% in the 2023 cohort to 12.5\% in the 2026 cohort.
In contrast, images, video, audio, and 3D data collectively account for over 70\% of bytes in the 2026 cohort (Figure~\ref{fig:dataset-shift-a}).

Dataset provenance is also changing. Sensor recordings and simulation outputs together account for 43.6\% of storage in the 2026 cohort (Figure~\ref{fig:dataset-shift-b}).
Unlike collected (\texttt{found}) content from web pages, books, and code, these datasets often contain physical measurements and simulated states, represented as media or numerical arrays such as robot telemetry and climate grids. Together, these trends indicate that dataset storage increasingly extends beyond text to encompass diverse media and structured numerical data.

\begin{figure}[!tbp]
    \centering
    \begin{subfigure}[t]{0.48\columnwidth}
      \centering
      \includegraphics[width=\linewidth]{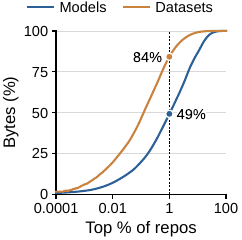}
      \caption{Storage concentration.}
      \label{fig:artifact-concentration-a}
    \end{subfigure}\hfill
    \begin{subfigure}[t]{0.48\columnwidth}
      \centering
      \includegraphics[width=\linewidth]{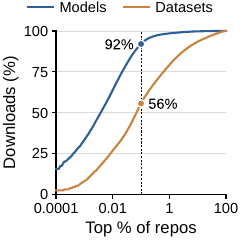}
      \caption{Download concentration.}
      \label{fig:artifact-concentration-b}
    \end{subfigure}
    \vspace{-0.8em}
    \caption{Storage is more concentrated for datasets; downloads are more concentrated for models.\vspace{-0.8em}}
    \Description{Storage is more concentrated for datasets; downloads are more concentrated for models.}
    \label{fig:artifact-concentration}
  \end{figure}

\noindent\textbf{A small number of repositories hold most dataset bytes.}
To understand where this growing footprint accumulates, we examine repository size distribution. \textit{The largest 1\% of datasets hold 84\% of dataset storage, compared with 49\% for models} (Figure~\ref{fig:artifact-concentration-a}). Repositories larger than 1\,TB account for 72\% of dataset bytes despite representing only 0.46\% of repositories. 
Most datasets are small benchmarks or task-specific collections, whereas a handful of massive collections dominate the storage footprint.

\begin{figure}[!tbp]
    \centering
    \begin{subfigure}[t]{0.48\columnwidth}
      \centering
      \includegraphics[width=\linewidth]{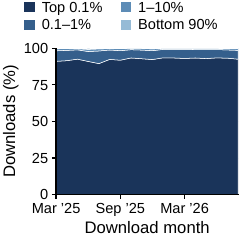}
      \caption{Model download shares.}
      \label{fig:artifact-download-concentration-trends-a}
    \end{subfigure}\hfill
    \begin{subfigure}[t]{0.48\columnwidth}
      \centering
      \includegraphics[width=\linewidth]{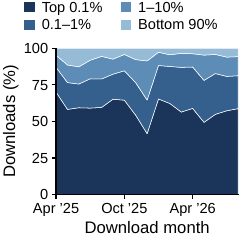}
      \caption{Dataset download shares.}
      \label{fig:artifact-download-concentration-trends-b}
    \end{subfigure}
    \vspace{-0.8em}
    \caption{Model downloads remain concentrated in a small hot set, while dataset demand stays more distributed.\vspace{-0.8em}}
    \Description{Model downloads remain concentrated in a small hot set, while dataset demand stays more distributed.}
    \label{fig:artifact-download-concentration-trends}
  \end{figure}

\noindent\textbf{Dataset downloads are less concentrated than model downloads.}
Download demand tells a different story. The top 0.1\% of dataset repositories receive 55.7\% of downloads, compared with 92.0\% for models (Figure~\ref{fig:artifact-concentration-b}). The monthly breakdown in Figure~\ref{fig:artifact-download-concentration-trends} also shows the same pattern over time. 
Thus, while a few large datasets dominate storage, serving dataset downloads requires reaching a broader set of repositories. A cache covering the same fraction of repositories would capture a smaller share of dataset downloads than model
downloads. 

\begin{ImplBox}
\noindent\textbf{Prioritize large datasets for storage optimization and broader caching for efficient delivery.}
Optimizing the storage of a small number of very large datasets,
through techniques such as compression, can yield substantial
overall savings. However, because dataset downloads are less
concentrated than model downloads, achieving comparable cache
hit rates requires caching a larger fraction of dataset storage.
\end{ImplBox}

\subsection{Dataset Lineage Reveals Opportunities and Limits for Reuse}
\label{sec:dataset-lineage}
\label{sec:dataset-redundancy}

Like models, datasets are often derived from existing ones by filtering for specific records, adding annotations, or re-encoding data. For example, one dataset extracts only educational documents from FineWeb~\cite{penedo2024fineweb}.
We therefore examine dataset lineage, the relationships between datasets and their parents, to measure how much content derived datasets can share with their parents. Lineage exposes reuse even when derived datasets differ at the byte level.

  \begin{figure}[!tbp]
    \centering
    \begin{subfigure}[t]{0.48\columnwidth}
      \centering
      \includegraphics[width=\linewidth]{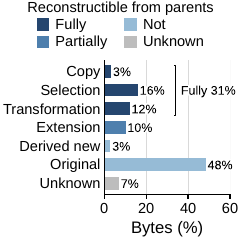}
      \caption{Storage by lineage class.}
      \label{fig:dataset-lineage-a}
    \end{subfigure}\hfill
    \begin{subfigure}[t]{0.48\columnwidth}
      \centering
      \includegraphics[width=\linewidth]{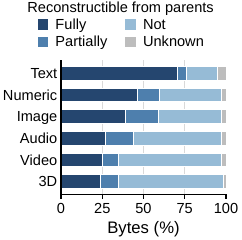}
      \caption{Reconstruction by modality.}
      \label{fig:dataset-lineage-b}
    \end{subfigure}
    \vspace{-0.8em}
    \caption{Dataset lineage offers substantial reconstruction potential, especially for text.\vspace{-0.8em}}
    \Description{Dataset lineage offers substantial reconstruction potential, especially for text.}
    \label{fig:dataset-lineage}
  \end{figure}

\noindent\textbf{Dataset lineage reveals opportunities to share content.}
For each dataset we identify its parents, the datasets it was built from,
whether or not they are on the Hub, and classify derived datasets into five
groups.
\emph{Copies} store parent records unchanged (three repositories re-upload
the 7.7\,TB DiffusionDB image set).
\emph{Selections} keep a subset of parent records (FineWeb-Edu keeps the
educational pages of FineWeb~\cite{penedo2024fineweb}).
\emph{Transformations} apply a deterministic procedure, such as format
conversion, to every record (Lichess converts its PGN chess-game dumps to
Parquet).
\emph{Extensions} store parent records together with information that cannot
be recomputed from them (FineTranslations stores FineWeb-2~\cite{penedo2025fineweb2pipelinescale} pages with their
English machine translations).
\emph{Derived new content} is generated from parent records without storing them
(DFNDR-2B~\cite{faghri2025mobileclip2} stores synthetic captions and embeddings for DFN-2B~\cite{mobileclip2024} images, but not
the images).
Together, these derived datasets account for 45\% of dataset storage
(Figure~\ref{fig:dataset-lineage-a}).

These classes help distinguish how parent content could be reused.
Copies, selections, and transformations together account for 31\% of dataset
bytes and are, in principle, fully reconstructible from their parents.
Extensions account for another 10\% and are partially reconstructible; storing only their added information would avoid duplicating
parent content.

\noindent\textbf{Text datasets can be stored and reconstructed more efficiently than other modalities.}
Text datasets usually have greater reconstruction potential (Figure~\ref{fig:dataset-lineage-b}), because they frequently build on
existing corpora through filtering, cleaning, and re-encoding. For audio, video, or 3D datasets, a larger
share of bytes cannot be reconstructed from identified parents. As newer
dataset cohorts devote more storage to media
(Section~\ref{sec:dataset-content}), it will be harder to achieve the same level of reuse as text datasets. 

\begin{ImplBox}
\noindent\textbf{Use lineage to reduce redundant dataset storage.}
Track parent references and reproducible transformations so derivatives can
reuse parent content. For extensions, retain the added information alongside
references to the parent records.
\end{ImplBox}

\subsection{Parquet by Default, but Not Tuned for ML}
\label{sec:dataset-formats}
\label{sec:dataset-compression}
\label{sec:dataset-parquet}

We now look
at how records are organized and stored within individual datasets. The file
format determines how records are encoded, grouped, and compressed,
affecting both storage size and loading efficiency. 

  \begin{figure}[!tbp]
    \centering
    \begin{subfigure}[t]{0.48\columnwidth}
      \centering
      \includegraphics[width=\linewidth]{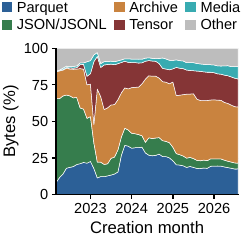}
      \caption{File-format storage shares.}
      \label{fig:dataset-formats-a}
    \end{subfigure}\hfill
    \begin{subfigure}[t]{0.48\columnwidth}
      \centering
      \includegraphics[width=\linewidth]{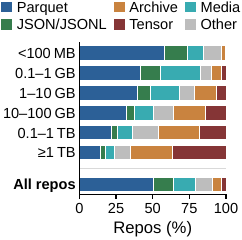}
      \caption{File format by repository size.}
      \label{fig:dataset-formats-b}
    \end{subfigure}
    \vspace{-0.8em}
    \caption{Archives and tensor containers occupy a growing storage share, especially in large repositories.\vspace{-0.8em}}
    \Description{Archives and tensor containers occupy a growing storage share, especially in large repositories.}
    \label{fig:dataset-formats}
  \end{figure}

\noindent\textbf{Libraries often choose Parquet for users.} Archives (e.g., tar and ZIP) and tensor containers (e.g., NumPy and HDF5) are widely used for media and numerical data, and together hold most dataset bytes (Figure~\ref{fig:dataset-formats}). By repository count, however, Parquet is the most common format, appearing in 52.4\% of dataset repositories. Its widespread use is partly driven by common upload tools: writer metadata shows that many of these datasets were uploaded using \texttt{push\_to\_hub} or LeRobot, which use Parquet as their default format.

Introduced in 2013 for analytical workloads in
Hadoop~\cite{ledem2017arrowparquet}, Parquet organizes data by column and
stores statistics for groups of rows~\cite{parquet,zeng2023columnar}.
Training, however, often reads complete examples in a scan. Parquet footers and column metadata add little storage overhead at only 0.11\% of file bytes, but it remains unclear how much
Parquet's analytical features help with these reads. To understand how its features and defaults fit the workload, we inspect footers and use a stratified sample for detailed column statistics.

  \begin{figure}[!tbp]
    \centering
    \begin{subfigure}[t]{0.48\columnwidth}
      \centering
      \includegraphics[width=\linewidth]{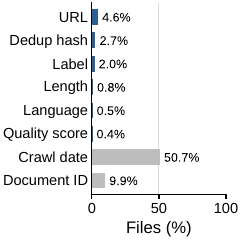}
      \caption{Files allowing half the row groups to be skipped.}
      \label{fig:parquet-format-a}
    \end{subfigure}\hfill
    \begin{subfigure}[t]{0.48\columnwidth}
      \centering
      \includegraphics[width=\linewidth]{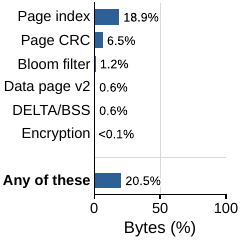}
      \caption{Feature use by byte share.}
      \label{fig:parquet-format-b}
    \end{subfigure}
    \vspace{-0.8em}
    \caption{Common ML filters skip little sampled text data. Advanced features are rare across inspected Parquet bytes.\vspace{-0.8em}}
    \Description{Common ML filters skip little sampled text data. Advanced features are rare across inspected Parquet bytes.}
    \label{fig:parquet-format}
  \end{figure}

\noindent\textbf{Analytical features save little I/O for common training reads.}
Parquet reduces query I/O by reading only selected
columns and using row-group statistics to skip irrelevant groups. However, for ML workloads,
reading selected columns saves little because the main payload dominates each
record. For example, the text column occupies a median 94.6\% of
bytes while additional fields occupy little. Images and audio are stored as opaque binary values and must be
read in full.

Row-group statistics also offer little pruning for common ML filters. Among
sampled text files with at least four row groups, only a small minority allow
half the groups to be skipped using filters such as quality score, language,
or document length (Figure~\ref{fig:parquet-format-a}). The ranges of values
in different row groups overlap too much to rule out many groups. Crawl dates
are an exception because directory partitioning by date can also support this filter. Advanced features are rarely enabled (Figure~\ref{fig:parquet-format-b}). In these datasets, Parquet primarily serves as a container for storing and scanning records.

  \begin{figure}[!tbp]
    \centering
    \begin{subfigure}[t]{0.48\columnwidth}
      \centering
      \includegraphics[width=\linewidth]{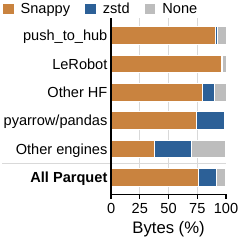}
      \caption{Compression codec by writer.}
      \label{fig:parquet-compression-a}
    \end{subfigure}\hfill
    \begin{subfigure}[t]{0.48\columnwidth}
      \centering
      \includegraphics[width=\linewidth]{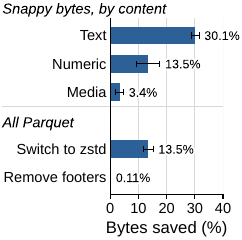}
      \caption{zstd savings over Snappy.}
      \label{fig:parquet-compression-b}
    \end{subfigure}
    \vspace{-0.8em}
    \caption{Changing Parquet's compression defaults offers greater savings than eliminating metadata overhead.\vspace{-0.8em}}
    \Description{Changing Parquet's compression defaults offers greater savings than eliminating metadata overhead.}
    \label{fig:parquet-compression}
  \end{figure}

\noindent\textbf{Compression defaults leave simple savings untapped.}
The larger storage opportunity lies in compression.
As the default compression codec for uploads, Snappy is used for nearly all text bytes written through \texttt{push\_to\_hub} (Figure~\ref{fig:parquet-compression-a}). However, its widespread use does not imply it is the most storage-efficient choice. Recompressing sampled row groups with zstd at level~1 reduces text storage by 30.1\% compared with Snappy.
Although zstd provides smaller gains for numerical arrays and little
gain for encoded media (Figure~\ref{fig:parquet-compression-b}), 
applying it to existing Snappy
files would save an estimated 13.5\% of Hub Parquet storage, or 0.65\,PB.
Using zstd also improves text scan throughput (Section~\ref{sec:new-format}).
For new uploads, these gains require only a compression-setting change,
keeping the same format and schema.

\begin{ImplBox}
\noindent\textbf{Explore Parquet configurations tailored to ML workloads.}
The zstd results show that tuning a single Parquet setting can reduce storage and improve text scan throughput. More broadly, compression, row-group size, and encoding should be optimized for ML workloads.
\end{ImplBox}

\subsection{Established Formats Remain Competitive for Dataset Loading}
\label{sec:new-format}
\label{sec:dataset-layout}

To see whether alternative formats bring further benefits,
we compare Lance~\cite{pace2025lance} and Vortex~\cite{vortex} with Parquet
and WebDataset tar~\cite{aizman2019webdataset}. Because format benefits
depend on how applications read data, we test three loading paths:
sequential scans, map-style random reads,
and direct record lookups.

Our evaluation uses FineWeb text~\cite{penedo2024fineweb}, CC3M images~\cite{sharma2018conceptual}, LibriSpeech audio~\cite{panayotov2015librispeech}, and OpenVid-1M video~\cite{nan2025openvid}, each converted into 16 aligned shards. We evaluate Parquet with Snappy or zstd, WebDataset tar with and without a byte-offset index, Lance, and Vortex. For each format, we compare loading through the Hugging Face \texttt{datasets} library with direct access through its native reader.\footnote{We test Lance~2.2 and Vortex~0.88. Parquet follows the layout produced by \texttt{datasets} before version~4.0: row groups of 100 records, or 1,000 rows for text.} We measure loading throughput both before and after tokenization or media decoding, as well as conversion time, storage size, and loader CPU and memory usage.

  \begin{figure}[!tbp]
    \centering
    \includegraphics[width=\columnwidth]{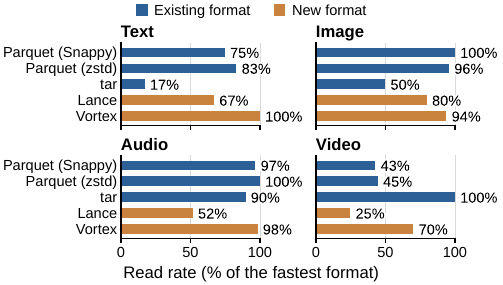}
    \vspace{-1.6em}
    \caption{No format consistently outperforms established containers in sequential reads.}
    \Description{No format consistently outperforms established containers in sequential reads.}
    \label{fig:format-sequential}
  \end{figure}

\noindent\textbf{Modality and decoding limit the gains from faster record reads.}
No format leads across modalities (Figure~\ref{fig:format-sequential}).
Vortex reads text fastest, while Parquet performs similarly to Vortex on
images and audio. For video, tar leads, but it struggles with small text records
because of per-record header parsing in Python. Parquet's text gap also
narrows with zstd; without compression, it matches Vortex in a single-shard
experiment.

Training pipelines must turn stored records into model inputs, typically by
tokenizing text or decoding images, audio, and video during loading~\cite{murray2021tfdata,isenko2022bottleneck}.
These operations reduce the performance differences between formats because they consume 7--60$\times$ more CPU time than reading the records themselves. With parallel decoding, every configuration achieves at least 78\% of the fastest end-to-end throughput. Faster record reads therefore provide only modest gains in the full pipeline, allowing established formats to remain competitive for sequential training.

  \begin{figure}[!tbp]
    \centering
    \includegraphics[width=\columnwidth]{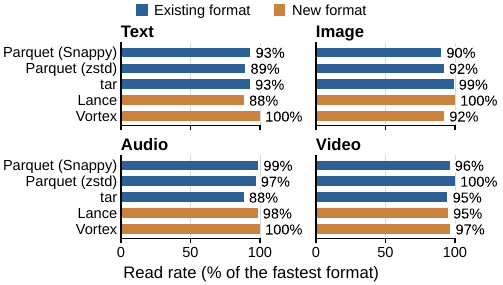}
    \vspace{-1.6em}
    \caption{Map-style random reads have similar latency across source formats.}
    \Description{Map-style random reads have similar latency across source formats.}
    \label{fig:format-mapstyle}
  \end{figure}

\noindent\textbf{The loader can hide the source format's random-access behavior.}
Training also needs to mix examples, but this need does not always translate
into random reads from source files. Hugging Face's \texttt{datasets} library
provides dataset objects that
PyTorch's \texttt{DataLoader} uses to retrieve examples and construct training batches~\cite{hfdocs2026pytorch}.
These objects support two access patterns:
\emph{iterable-style} datasets return examples sequentially, while
\emph{map-style} datasets allow examples to be accessed by index~\cite{pytorch2026data}.
The iterable-style loading path shuffles the order of shards and uses a bounded
buffer to mix records in memory after reading each shard sequentially. This gives
approximate shuffling without random reads from files~\cite{hfdocs2026datasettypes}.

In the map-style loading path, Hugging Face's \texttt{datasets} library
prepares a local Apache Arrow cache from source files. The resulting
\texttt{Dataset} object serves indexed reads from that
cache~\cite{hfdocs2026datasettypes}.
As a result, payload read latency is nearly identical across source formats (Figure~\ref{fig:format-mapstyle}). Once conversion is complete, the Arrow cache determines training read performance, so random-access optimizations in the original source files provide little benefit.

\begin{figure}[t]
    \centering
    \includegraphics[width=\columnwidth]{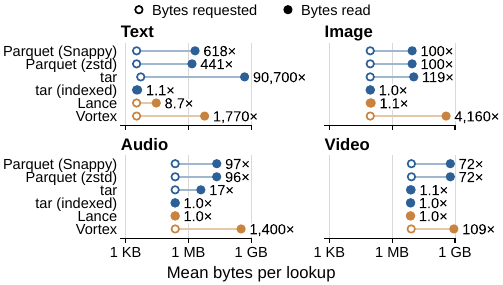}
    \caption{Read amplification in random record lookups with the native format readers.}
    \Description{Read amplification in random record lookups with the native format readers.}
    \label{fig:format-random}
    \vspace{-13pt}
\end{figure}

\noindent\textbf{Random record lookups can incur substantial read amplification.}
To isolate source-format behavior, we bypass the \texttt{datasets} Arrow
cache and retrieve individual records directly from source files using each
format's native reader. Figure~\ref{fig:format-random} measures read
amplification as the ratio of bytes read to bytes requested: \emph{bytes
requested} is the payload of the target record, such as one text document
or image, while \emph{bytes read} is the data the reader reads from source
files to retrieve it. In our tested layout, Parquet reads an entire row
group per lookup, resulting in 72--618$\times$ amplification and roughly
600\,MB read per video lookup; Vortex incurs 109--4,160$\times$
amplification. Without an index, tar scans the shard's member headers up to
the target record, reading 478\,MB per lookup for small text records. By
contrast, Lance and tar with a lightweight byte-offset index limit
amplification to at most 8.7$\times$.
These results show that efficient random access depends on record layout
and indexing, and that established formats can also support it.

\begin{ImplBox}
\noindent\textbf{Evaluate formats by end-to-end application performance.}
Various factors like indexing, decoding, and intermediate caches determine whether format-level
improvements translate into application gains. Indexes reduce read
amplification in direct lookups, while decoding can dominate sequential
loading and intermediate caches can hide differences between source formats.
\end{ImplBox}

Dataset management thus involves both relationships across collections and
organization within them. Lineage exposes content that derivatives can
share, while compression, record layout, and loading paths determine the cost
of storing and using each dataset.

\section{Related Work}
\label{sec:related}

\noindent\textbf{ML hub characterization and lineage.}
Studies of Hugging Face and related hubs examine model reuse and supply-chain
risks~\cite{jiang2023ptm,castano2024evolution,taraghi2024reuse}, link models
to downstream code~\cite{jiang2024peatmoss}, audit dataset documentation and
licensing~\cite{yang2024datasetcards,longpre2024provenance}, and trace
parent--child relationships between
models~\cite{horwitz2025atlas,laufer2025anatomy}.
These studies emphasize repository relationships, documentation, and metadata.
We focus on the storage workload: what occupies space, how download demand is
distributed, and where artifacts can share content. This follows earlier
file-system, deduplication, and backup studies that connected access patterns
and redundancy to storage system
design~\cite{agrawal2007fiveyear,meyer2011dedup,wallace2012backup,meister2012hpcdedup,su2024compressibility}.
We combine file-level measurements with semantic labels inferred by an LLM
agent (Section~\ref{sec:method:labeling}) to connect storage, demand, and
lineage even when repository metadata is incomplete.

\noindent\textbf{Model storage, compression, and checkpoints.}
Pruning and quantization reduce inference
costs~\cite{han2016deepcompression,frantar2022gptq,lin2024awq}, while
parameter-efficient fine-tuning produces lightweight
adapters~\cite{hu2022lora,dettmers2023qlora}. Other work targets lossless weight
compression~\cite{hershcovitch2025zipnn,heilper2025lossless}, delta
representations for fine-tuned
models~\cite{liu2024bitdelta,yao2025deltazip,sheng2024slora,wang2026zipllm}, and lineage-aware
model management
systems~\cite{miao2017modelhub,vartak2018mistique,pal2025modellakes}.
Checkpoint systems compress training states for
recovery~\cite{eisenman2022checknrun,chen2020lccheckpoint,li2024excp}, and
floating-point time-series codecs exploit bit-level similarity between
values~\cite{pelkonen2015gorilla,chiarot2023survey}.
Our study shows where these techniques could help at hub scale. Quantized
variants dominate storage among models with known lineage
(Section~\ref{sec:quantized-models}), and fine-tunes cluster around popular
parents (Section~\ref{sec:finetuned-models}). The Hub also preserves large
checkpoint histories in rarely downloaded repositories. We measure the
similarity in these related weights and evaluate how exact deduplication
and encoding weight differences reduce storage (Section~\ref{sec:checkpoints}).

\noindent\textbf{Dataset formats, deduplication, and lineage.}
Columnar formats such as Parquet and Lance~\cite{parquet,arrow,pace2025lance}
and containers such as WebDataset, Deep Lake, and
Zarr~\cite{aizman2019webdataset,hambardzumyan2023deeplake,zarr} offer different
ways to organize training data, with consequences for loading
efficiency~\cite{isenko2022bottleneck}. Storage systems eliminate repeated
content across files through content-defined
chunking~\cite{zhu2008datadomain,xia2016fastcdc,xia2016dedupsurvey,hf2024xetchunks},
while dataset-versioning systems balance storing derived tables against
reconstructing them on
demand~\cite{bhattacherjee2015versioning,huang2017orpheusdb,dvc}.
We connect these approaches to the content and access patterns found on the
Hub. Lineage distinguishes derivatives that could be reconstructed from
parents from extensions that also require added information
(Section~\ref{sec:dataset-lineage}); the shift toward media changes the
scope for reuse (Section~\ref{sec:dataset-modality}). Our format analysis
and loading experiments show how compression, record layout, and loading
paths affect storage and performance, including gains within established
formats (Sections~\ref{sec:dataset-formats} and~\ref{sec:new-format}).

\section{Conclusion}
This paper presents a four-year characterization of model and dataset workloads on Hugging Face. Our findings reveal a growing mismatch between storage consumption and download demand. Model downloads concentrate in a small set of popular repositories, whereas large checkpoint histories receive few downloads. Conversely, dataset storage is dominated by a few massive repositories, while dataset downloads are distributed far more broadly. We also identify substantial opportunities to reduce storage by exploiting relationships among artifacts. Quantized models share identical tensors, fine-tunes and checkpoints retain numerical similarity, and many dataset derivatives can be reconstructed from their parents.
Our data loading experiments further show that performance depends on compression, data layout, and the end-to-end loading pipeline, with no single format consistently outperforming others. 

Together, these findings highlight the need for ML artifact management systems that jointly consider storage footprint, access patterns, artifact relationships, and application requirements. Data management should make artifact relationships a first-class consideration in storage and serving systems. By recording model and dataset lineage alongside reproducible transformations, ML hubs can make informed decisions about which artifacts to store, share, or reconstruct based on access demand and retrieval cost. Such systems can reduce storage costs while preserving the availability and reproducibility essential to ML development and research.

\bibliographystyle{ACM-Reference-Format}
\bibliography{references}

\clearpage

\end{document}